\documentclass[final,5p,times,twocolumn]{elsarticle}
\biboptions{sort&compress}
\usepackage{amsmath,amssymb}
\usepackage{courier}
\usepackage{orcidlink}
\newenvironment{acknowledgments}{\section*{Acknowledgments}}{}
\usepackage{hyperref}
\hypersetup{pdftitle={Primordial Cosmological Perturbations in General f(T,phi,X) Gravity},
            pdfauthor={Giovanni Otalora and Eduardo Ubilluz}}
\journal{Physics Letters B}

\begin{document}
\begin{frontmatter}

\title{Primordial perturbations in general $f(T,\phi,X)$ gravity}

\author[uta]{Eduardo Ubilluz\,\orcidlink{0009-0006-7679-075X}}

\makeatletter
\@eadauthor={Eduardo Ubilluz}
\makeatother
\ead{eduardo.ubilluz.ticona@alumnos.uta.cl }

\author[uta]{Giovanni Otalora\,\orcidlink{0000-0001-6753-0565}}
\makeatletter
\@eadauthor={Giovanni Otalora}
\makeatother
\ead{giovanni.otalora@academicos.uta.cl}

\affiliation[uta]{organization={Departamento de F\'isica, Facultad de Ciencias, Universidad de Tarapac\'a},
  addressline={Casilla 7-D}, city={Arica}, country={Chile}}

\begin{abstract}
We study inflation in the \(f(T,\phi,X)\) sector of teleparallel
Horndeski gravity. The kinetic term \(X\) can enter the Lagrangian
nonlinearly and couple to the torsion scalar \(T\) and the inflaton \(\phi\). We derive the background equations and use the
ADM tetrad formalism to obtain the quadratic actions and Mukhanov--Sasaki
equations for scalar and tensor modes. For \(f_{,TT}\ne0\), kinetic interactions can modify both the scalar
sound speed and the effective mass of the curvature perturbation.
This torsion-induced mass shifts the scalar tilt and can drive slow
superhorizon evolution analogous to that in solid inflation. Tensor
modes propagate at the speed of light, and the evolution of \(f_{,T}\)
modifies the tensor consistency relation. In slow roll, we derive analytic expressions for the
primordial spectra, spectral indices, and tensor-to-scalar ratio at first
order, and for the runnings at second order. The full mode equations
can be integrated numerically both within and beyond this regime.
Together, these results provide a general framework for testing specific
\(f(T,\phi,X)\) inflationary models against observations.
\end{abstract}


\end{frontmatter}

\section{Introduction}\label{Introduction}

Primordial fluctuations probe both inflationary dynamics and
gravity~\cite{Guth:1980zm,Starobinsky:1980te,Linde:1981mu,Albrecht:1982wi}.
In single-field \(k\)-inflation on an attractor, the dominant curvature
mode freezes outside the sound horizon~\cite{Armendariz-Picon:1999hyi,Garriga:1999vw}.
In solid inflation, an isotropic elastic medium described by three
scalar fields~\cite{Gruzinov:2004ty,Endlich:2012pz} sustains anisotropic
stress that drives superhorizon evolution~\cite{Sitwell:2013kza,Celoria:2019oiu}.
Ballesteros et al.~\cite{Ballesteros:2018wlw} identified an effective
curvature mass as a mechanism for such evolution and showed that,
in solid inflation, a reduced longitudinal sound speed can enhance
the curvature power spectrum on uniform-density slices, with
implications for primordial black hole formation that depend
on reheating.

In scalar-torsion inflation, a similar evolution has a gravitational
origin. The antisymmetric tetrad equations constrain scalar
perturbations~\cite{Wu:2016dkt}, and nonlinear torsion dependence
can generate an effective curvature mass, as shown in our previous
study of \(f(T,\phi)\) inflation~\cite{GonzalezEspinoza:2020azh}.
This framework has been applied to inflationary reconstruction,
Higgs-like inflation and primordial black hole
formation~\cite{GonzalezEspinoza:2021pws,Kumar:2025apf,Villalobos-Silva:2026deu}.

In this Letter, we extend this analysis to \(f(T,\phi,X)\) gravity,
a sector of teleparallel Horndeski gravity~\cite{Hohmann:2018dqh,Bahamonde:2019shr}
complementary to theories with derivative couplings to
curvature~\cite{Horndeski:1974wa,Amendola:1993uh,Capozziello:1999xt,Sushkov:2009hk,Germani:2010hd}.
Nonlinear kinetic terms and couplings of \(X\) to torsion and the
inflaton can modify both the scalar sound speed and the effective
curvature mass. Using the covariant tetrad formulation~\cite{Krssak:2015oua}
and the ADM decomposition~\cite{Arnowitt:1962hi,Arnowitt:1959ah,Arnowitt:1960es},
we derive the full scalar and tensor mode equations and obtain
general analytical expressions for the inflationary observables
in the slow-roll approximation.

\section{Teleparallel Gravity}
\label{sec:TG}

In the teleparallel formulation, torsion is the field strength of local
translations~\cite{Early-papers5,Early-papers6,Aldrovandi-Pereira-book,Pereira:2019woq}.
The tetrad defines \(g_{\mu\nu}=\eta_{AB}e^A{}_\mu e^B{}_\nu\), with
\(\eta_{AB}=\mathrm{diag}(-1,1,1,1)\) and \(e=\det(e^A{}_\mu)=\sqrt{-g}\).
The inertial spin connection \(\omega^A{}_{B\mu}\) is flat and
transforms together with the tetrad under local Lorentz transformations.
Writing \(D_\mu e^A{}_\nu=\partial_\mu e^A{}_\nu+
\omega^A{}_{B\mu}e^B{}_\nu\), we define
\begin{align}
 T^\rho{}_{\mu\nu}&=e_A{}^\rho(D_\mu e^A{}_\nu-D_\nu e^A{}_\mu),
 \label{eq:torsion_tensor}\\
 K^{\mu\nu}{}_\rho&=-\tfrac12
 (T^{\mu\nu}{}_\rho-T^{\nu\mu}{}_\rho-T_\rho{}^{\mu\nu}),
 \label{eq:contortion}\\
 S_\rho{}^{\mu\nu}&=\tfrac12
 (K^{\mu\nu}{}_\rho+\delta^\mu_\rho T^{\alpha\nu}{}_\alpha
 -\delta^\nu_\rho T^{\alpha\mu}{}_\alpha).
 \label{eq:superpotential}
\end{align}
Our torsion scalar is \(T=S_\rho{}^{\mu\nu}T^\rho{}_{\mu\nu}\).
With \(\kappa^2=8\pi G\), the Lagrangian \(-eT/(2\kappa^2)\) is
equivalent to the Einstein--Hilbert Lagrangian up to a boundary term.
Nonlinear dependence on \(T\) and nonminimal scalar--torsion couplings
generally lead to distinct field equations~\cite{Cai:2015emx}.

\section{\texorpdfstring{$f(T,\phi,X)$}{f(T,phi,X)} gravity}
\label{sec:fTphiX}

We consider the action
\begin{equation}
 S=\int d^4x\,e\,f(T,\phi,X),\qquad
 X=-\tfrac12 g^{\mu\nu}\partial_\mu\phi\,\partial_\nu\phi .
 \label{eq:fTphiX_action}
\end{equation}
Variation with respect to the tetrad and scalar field gives
\begin{align}
 0={}&2f_{,T}\mathring G_{\mu\nu}
       +4S_{\mu\nu}{}^\rho\partial_\rho f_{,T}
       +g_{\mu\nu}(f-Tf_{,T})\notag\\
    &+f_{,X}\partial_\mu\phi\,\partial_\nu\phi ,
       \label{eq:fTphiX_field_equations}\\
 0={}&\mathring\nabla_\mu(f_{,X}\partial^\mu\phi)+f_{,\phi},
       \label{Eq.Motion_phi}
\end{align}
where the ring denotes the Levi--Civita connection and its Einstein tensor.

\subsection{Cosmological background}
For the spatially flat FLRW tetrad $e^A{}_\mu=\mathrm{diag}(1,a,a,a)$
in Cartesian coordinates, the inertial spin connection vanishes
\cite{Krssak:2015oua}. With $H=\dot a/a$, $T=6H^2$, and
$X=\dot\phi^2/2$, the background equations become
\begin{align}
 f-2Xf_{,X}-2Tf_{,T}&=0,\label{Eq:Friedmann_first}\\
 f-2Tf_{,T}-4\dot Hf_{,T}-4H\dot f_{,T}&=0,
      \label{Eq:Friedmann_second}\\
 a^{-3}\tfrac{d}{dt}(a^3 f_{,X}\dot\phi)&=f_{,\phi}.
      \label{Eq:motion_scalar_back}
\end{align}

A constant-field de Sitter point, if present, satisfies
$f_*=2T_*f_{,T*}$ and $f_{,\phi*}=0$ at $T_*=6H_*^2$,
$H_*>0$, and $X_*=0$. Eliminating the homogeneous fluctuation
$\delta H$ with the Friedmann constraint gives
$\delta\ddot\phi+3H_*\delta\dot\phi+m_{\rm eff}^2\delta\phi=0$,
where
\begin{equation}
 m_{\rm eff}^2=-\frac{1}{f_{,X*}}\!
 \left[f_{,\phi\phi*}-
 \frac{2T_*f_{,T\phi*}^2}{f_{,T*}+2T_*f_{,TT*}}\right].
 \label{De_Sitter_attractor_condition}
\end{equation}
For $f_{,X*}>0$ and a nonzero denominator, the de Sitter fixed point
is linearly asymptotically stable against homogeneous perturbations
if $m_{\rm eff}^2>0$. A small negative mass squared induces a slowly
growing mode that drives the inflaton away from the fixed point,
allowing the background to enter the slow-roll inflationary regime,
provided the remaining slow-roll conditions are satisfied~\cite{Copeland:2006wr,Lyth:1998xn}.

For a rolling background, Eqs.~\eqref{Eq:Friedmann_first}
and~\eqref{Eq:Friedmann_second} imply the exact identity
$\epsilon=\delta_K+\delta_{f,T}$, where
\begin{equation}
 \epsilon=-\frac{\dot H}{H^2},\quad
 \delta_K=-\frac{Xf_{,X}}{2H^2f_{,T}},\quad
 \delta_{f,T}=\frac{\dot f_{,T}}{Hf_{,T}} .
\end{equation}
For $y=T,\phi,X$, the three terms $d_y=f_{,Ty}\dot y/(Hf_{,T})$
in $\delta_{f,T}=\sum_y d_y$ are denoted by
$\delta_T$, $\delta_{T\phi}$, and $\delta_{TX}$, respectively.
With $\mu=Tf_{,TT}/f_{,T}$, one has $\delta_T=-2\mu\epsilon$ and hence
$(1+2\mu)\epsilon=\delta_K+\delta_{T\phi}+\delta_{TX}$.
Writing $D=H^{-1}d/dt$ and $\delta_Y=DY/Y$ for
$Y=f_{,X},f_{,Ty},\dot y$, with $\delta_\phi\equiv\delta_{\dot\phi}$,
we obtain
\begin{align}
 D\delta_K&=\delta_K(\delta_{f_{,X}}+2\delta_\phi+2\epsilon-\delta_{f,T}),\notag\\
 Dd_y&=d_y(\delta_{f_{,Ty}}+\delta_{\dot y}+\delta_K),\qquad
 D\delta_{f,T}=\sum_y Dd_y .
 \label{eq:rate_dfT}
\end{align}
The rates are defined wherever their denominators are nonzero.
The remaining flows follow from \(D\epsilon=D\delta_K+D\delta_{f,T}\)
and \(\kappa_{f_{,T}}=D\delta_{f,T}/\delta_{f,T}\). In the
slow-roll regime $\epsilon$, $\delta_K$, $\delta_{f,T}$, and its three
components are small and vary slowly over a Hubble time.

\section{Cosmological Perturbations}
\label{sec:perturbations}

\subsection{Quadratic Action for Scalar Perturbations}
\label{subsec:scalar_action}

We study scalar perturbations about a spatially flat FLRW background
using the ADM line element
\begin{equation}
 ds^2=-N^2dt^2+h_{ij}(dx^i+N^i dt)(dx^j+N^j dt),
 \label{eq:adm_metric}
\end{equation}
where \(N\), \(N^i\), and \(h_{ij}\) are the lapse, shift, and spatial
metric. For \(\dot\phi\ne0\), we choose uniform-field slicing
(\(\delta\phi=0\)) and fix the scalar spatial gauge by \(E=0\).
Writing \(N=1+\alpha\), \(N_i=\partial_i\psi\),
and \(h_{ij}=a^2e^{2\mathcal R}\delta_{ij}\), we obtain the ADM coframe
\begin{equation}
 \hat e^0=N\,dt,\qquad
 \hat e^a=ae^{\mathcal R}\delta^a_i(dx^i+N^i dt),
 \label{eq:scalar_adm_coframe}
\end{equation}
with \(N^i=a^{-2}e^{-2\mathcal R}\partial^i\psi\).
We work in the Weitzenb\"ock gauge. With the spin connection fixed
to zero, a local Lorentz transformation of the tetrad alone generally
changes the action. We parametrize the tetrad by
\begin{equation}
 e^A{}_{\mu}=\Lambda^A{}_{B}\hat e^B{}_{\mu},\qquad
 \Lambda=\exp\mathcal X,\qquad \mathcal X_{AB}=-\mathcal X_{BA}.
 \label{eq:scalar_lorentz_tetrad}
\end{equation}
In the parity-even scalar sector, \(\partial^i\beta=h_a{}^i\mathcal X^a{}_0\)
parametrizes the longitudinal part of the tetrad boost. \ref{app:scalar_tetrad_torsion}
gives the tetrad and torsion components. Using \(e=Na^3 e^{3\mathcal R}\),
\(X=\dot\phi^2/(2N^2)\), and the background equations, we obtain
\begin{equation}
\begin{aligned}
 S^{(2)}={}&\int dt\,d^3x\,a^3\bigg\{
       -3\omega_1\dot{\mathcal R}^{\,2}+\omega_3\alpha^2\\
 &+\left(6H\omega_1-\frac{\omega_6}{H}\right)\alpha\dot{\mathcal R}\\
 &+2(\dot{\mathcal R}-H\alpha)
       \big(a^{-2}\omega_1\partial^2\psi+\omega_4\partial^2\beta\big)\\
 &+\frac{\omega_6}{3H}\alpha\big(\partial^2\beta+a^{-2}\partial^2\psi\big)
                 +\omega_5\mathcal R\,\partial^2\beta\\
 &-\frac{\omega_4}{3}\big(\partial^2\beta+a^{-2}\partial^2\psi\big)^2\\
 &+\frac{\omega_2}{a^2}
       \big[(\partial\mathcal R)^2-2\alpha\partial^2\mathcal R\big]
       \bigg\},
\end{aligned}
\label{eq:scalar_action_auxiliary}
\end{equation}
where $\partial^2=\delta^{ij}\partial_i\partial_j$ and the background
coefficients are
\begin{equation}
\begin{aligned}
 \omega_1&=-2(f_{,T}+2T f_{,TT}), & \omega_2&=-2f_{,T},\\
 \omega_3&=\omega_6+\omega_7+\omega_8, & \omega_4&=-4T f_{,TT},\\
 \omega_5&=4\dot f_{,T}, & \omega_6&=4TX f_{,TX},\\
 \omega_7&=2X^2 f_{,XX}, & \omega_8&=X f_{,X}-\tfrac12 T\omega_1.
\end{aligned}
\label{eq:scalar_background_coefficients}
\end{equation}

The boost potential $\beta$ enters only through $\partial^2\beta$ and
is auxiliary, as are the lapse $\alpha$ and shift potential $\psi$. For $k\ne0$ and $f_{,T}\ne0$, varying Eq.~\eqref{eq:scalar_action_auxiliary}
with respect to $\psi$ and $\beta$ and using
$\omega_1-\omega_4=\omega_2$ gives
\begin{align}
 \alpha&=\frac{\dot{\mathcal R}}{H}
               -\frac{\omega_5}{2H\omega_2}\mathcal R,
 \label{eq:scalar_lapse_constraint}\\
 \frac{2\omega_4}{3}\big(\partial^2\beta+a^{-2}\partial^2\psi\big)
       &=2\omega_1(\dot{\mathcal R}-H\alpha)+\frac{\omega_6}{3H}\alpha .
 \label{eq:scalar_shift_constraint}
\end{align}
When $f_{,TT}\ne0$, substituting these constraints into
Eq.~\eqref{eq:scalar_action_auxiliary} eliminates the auxiliary fields.
The curvature perturbation is the single propagating scalar on this
background, with quadratic action
\begin{equation}
 S^{(2)}=\int dt\,d^3x\,a^3 Q_s
 \left[\dot{\mathcal R}^{\,2}-\frac{c_s^2}{a^2}(\partial\mathcal R)^2
                 -m^2\mathcal R^2\right],
 \label{eq:scalar_action_reduced}
\end{equation}
where
\begin{align}
 Q_s&=\frac{Xf_{,X}}{H^2c_s^2}=\frac{\omega_2\delta_K}{c_s^2},
 \label{eq:scalar_kinetic_coefficient}\\
 c_s^2&=\left[1+\frac{2X}{f_{,X}}
       \left(f_{,XX}-\frac{f_{,TX}^2}{f_{,TT}}\right)\right]^{-1}.
 \label{eq:scalar_sound_speed}
\end{align}
Stability against ghosts and gradient instabilities requires $Q_s>0$
and $c_s^2>0$, respectively. To express the effective mass in terms
of the background flow parameters, we define
\[
 \Xi\equiv c_s^2\frac{f_{,T}f_{,TX}}{f_{,X}f_{,TT}}
       =\frac{\omega_2\omega_6}{2H^2\omega_4 Q_s}.
\]
For $\delta_\phi\ne0$, this coefficient can equivalently be written as
$\Xi=-3c_s^2\delta_{TX}/(2\mu\delta_K\delta_\phi)$.
Using $\dot\omega_2/(H\omega_2)=\delta_{f,T}$ and
$\omega_4=2\mu\omega_2$, the mass parameter
$\eta_{\mathcal R}\equiv m^2/(3H^2)$ takes the exact form
\begin{equation}
\begin{aligned}
 \eta_{\mathcal R}={}&
    \frac{1}{3}\Bigg\{\frac{d}{d\ln a}\big[(1-\Xi)\delta_{f,T}\big]\\
 &+(3+\eta-\epsilon-2\delta_{f,T})(1-\Xi)\delta_{f,T}\\
 &+\left[1-\frac{3c_s^2(1+2\mu)}{2\mu\delta_K}\right]\delta_{f,T}^{\,2}\Bigg\},
\end{aligned}
\label{eq:scalar_effective_mass}
\end{equation}
where $\mu=T f_{,TT}/f_{,T}$ and
\begin{equation}
 \eta\equiv\frac{\dot Q_s}{H Q_s}
   =\delta_{f_{,X}}+2\delta_\phi+2\epsilon-2s,\qquad
 s\equiv\frac{\dot c_s}{Hc_s}.
\label{eq:scalar_flow_parameters}
\end{equation}
Where \(\Xi\ne0\), its evolution obeys
\(D\Xi/\Xi=2s+\delta_{f,T}+\delta_{f_{,TX}}-\delta_{f_{,X}}-\delta_{f_{,TT}}\).
For \(f=F(T,\phi)+P(\phi)X\), one recovers \(\Xi=0\), \(c_s=1\),
and the first-order curvature mass of Ref.~\cite{GonzalezEspinoza:2020azh}.

In the Weitzenb\"ock gauge, the term
\(4\dot f_{,T}\mathcal R\,\partial^2\beta\) in
Eq.~\eqref{eq:scalar_action_auxiliary} couples the curvature perturbation
to the longitudinal tetrad boost. Eliminating the auxiliary fields
yields the mass in Eq.~\eqref{eq:scalar_effective_mass}, which vanishes
if \(f_{,T}\) remains constant along the background trajectory.

\subsection{Mukhanov--Sasaki Equation and Canonical Quantization}
\label{sec:MS}

In sound-horizon time, \(d\tau_s=c_s\,dt/a\), the canonically
normalized curvature perturbation is
\begin{equation}
 v=\tilde z\,\mathcal R,\qquad \tilde z^2=2a^2Q_s c_s .
 \label{eq:BMK-v}
\end{equation}
Up to a boundary term, Eq.~\eqref{eq:scalar_action_reduced} becomes
\begin{equation}
 S^{(2)}=\frac12\int d\tau_s\,d^3x\,
 \big[v'^2-(\partial v)^2-M^2v^2\big],
 \label{eq:BMK-action}
\end{equation}
where a prime denotes \(d/d\tau_s\). The Fourier modes obey
\begin{equation}
 v_k''+(k^2+M^2)v_k=0,\qquad
 M^2=\frac{a^2m^2}{c_s^2}-\frac{\tilde z''}{\tilde z}.
 \label{eq:BMK-MSk}
\end{equation}
Using \(\tilde z'/\tilde z=(aH/c_s)[1+(\eta+s)/2]\), we obtain the
exact effective mass
\begin{equation}
 \begin{aligned}
 \frac{M^2}{(aH/c_s)^2}
 ={}&3\eta_{\mathcal R}-\frac{\dot\eta+\dot s}{2H}\\
 &-\left(1+\frac{\eta+s}{2}\right)
   \left(2-\epsilon+\frac{\eta-s}{2}\right).
 \end{aligned}
 \label{eq:MS-exact}
\end{equation}

We quantize \(v\) by expanding the field operator in creation and
annihilation operators,
\begin{equation}
 \hat v(\tau_s,\mathbf x)=
 \int\frac{d^3k}{(2\pi)^3}\,
 \big[v_k(\tau_s)\hat a_{\mathbf k}
     +v_k^*(\tau_s)\hat a^\dagger_{-\mathbf k}\big]\,
 e^{i\mathbf k\cdot\mathbf x},
 \label{eq:BMK-quant}
\end{equation}
with \([\hat a_{\mathbf k},\hat a^\dagger_{\mathbf k'}]
=(2\pi)^3\delta^{(3)}(\mathbf k-\mathbf k')\).
For \(\hat\pi=\hat v'\), the equal-time commutator
\([\hat v(\mathbf x),\hat\pi(\mathbf y)]=i\delta^{(3)}(\mathbf x-\mathbf y)\)
fixes the Wronskian \(v_k v_k^{*\prime}-v_k^*v_k'=i\).

The e-fold derivatives of \(\epsilon,\eta,s,\eta_{\mathcal R}\) are
second order in slow roll, so we treat these parameters as constant
near sound-horizon crossing when solving the mode equation to first order.
Then \(aH/c_s\simeq-(1+\epsilon+s)/\tau_s\), and
Eq.~\eqref{eq:BMK-MSk} reduces to
\begin{equation}
 \begin{gathered}
 v_k''+\left(k^2-\frac{\tilde\nu^2-1/4}{\tau_s^2}\right)v_k=0,\\
 \tilde\nu\simeq\tfrac32+\delta\tilde\nu,\qquad
 \delta\tilde\nu=\epsilon+\tfrac12\eta+\tfrac32s-\eta_{\mathcal R}.
 \end{gathered}
 \label{eq:BMK-Bessel}
\end{equation}
With \(\tilde\nu\) fixed at its crossing value, the Bunch--Davies
condition \(v_k\sim e^{-ik\tau_s}/\sqrt{2k}\) for \(-k\tau_s\gg1\)
selects the normalized Hankel solution
\begin{equation}
 v_k(\tau_s)\simeq\frac{\sqrt{-\pi\tau_s}}{2}\,
 e^{i\pi(\tilde\nu+1/2)/2}H^{(1)}_{\tilde\nu}(-k\tau_s).
 \label{eq:BMK-vk}
\end{equation}

Let \(t_k\) denote sound-horizon crossing, \(c_s(t_k)k=a(t_k)H(t_k)\),
and let \(t_f\) be a common later time at which
\(x_f\equiv k c_s(t_f)/[a(t_f)H(t_f)]\ll1\).
The superhorizon amplitude of the dominant curvature mode,
\(\lvert\mathcal R_k\rvert=\lvert v_k\rvert/\tilde z\), follows from
Eq.~\eqref{eq:BMK-vk} to first order in slow roll,
\begin{equation}
 \begin{aligned}
 \lvert\mathcal R_k(t_f)\rvert\simeq{}&
 \frac{H_k}{2\sqrt{k^3 Q_{s k}c_{s k}^3}}
 \Big[1-\epsilon_k-s_k\\
 &\qquad+\mathcal C\,\delta\tilde\nu_k
       +\eta_{\mathcal R k}\ln x_f\Big].
 \end{aligned}
 \label{eq:BMK-Rk}
\end{equation}
Here the subscript \(k\) on a background quantity denotes evaluation at
\(t_k\), and \(\mathcal C=2-\ln 2-\gamma_E\simeq0.7296\), where
\(\gamma_E\) is the Euler--Mascheroni constant. The corresponding scalar power spectrum is
\begin{equation}
 \begin{aligned}
 \mathcal P_s(k,t_f)
 &\equiv \frac{k^3}{2\pi^2}|\mathcal R_k(t_f)|^2\\
 &\simeq \frac{H_k^2}{8\pi^2 Q_{s k}c_{s k}^3}
 \big[1-2(\epsilon_k+s_k)\\
 &\hspace{17mm}+2\mathcal C\,\delta\tilde\nu_k
                   +2\eta_{\mathcal R k}\ln x_f\big].
 \end{aligned}
 \label{eq:BMK-Ps}
\end{equation}
The logarithm assumes nearly constant \(\eta_{\mathcal R}\) and
\(\lvert\eta_{\mathcal R k}\ln x_f\rvert\ll1\).
For a varying mass, the dominant superhorizon mode satisfies
\(d\ln|\mathcal R_k|/dN\simeq-\eta_{\mathcal R}\) in slow roll,
with \(N=\ln a\). Relative to the spectrum
\(\mathcal P_s^{\rm fr}\) obtained by omitting the logarithm but
retaining the same crossing normalization, the late-time power is
\[
 \mathcal P_s(k,t_f)/\mathcal P_s^{\rm fr}(k)\simeq e^{-2I_k},\qquad
 I_k=\int_{N_k}^{N_f}\eta_{\mathcal R}(N)\,dN .
\]
For nearly constant \(\eta_{\mathcal R}\),
\(I_k\simeq\eta_{\mathcal R k}(N_f-N_k)\). Freezing the spectrum thus gives
a fractional error of approximately \(2|I_k|\) for \(|I_k|\ll1\).
Outside slow roll one can evolve Eq.~\eqref{eq:BMK-MSk} directly.
At fixed \(t_f\), \(\partial\ln x_f/\partial\ln k=1\). The scalar tilt
at first order and its running at second order are therefore
\begin{align}
 n_s-1
 &\equiv\left.\frac{\partial\ln\mathcal P_s}{\partial\ln k}\right|_{t_f}
 \simeq[-2\epsilon-\eta-3s+2\eta_{\mathcal R}]_k ,
 \label{eq:BMK-ns}\\
 \alpha_s
 &\equiv\frac{dn_s}{d\ln k}
 \simeq\big[-2\kappa\epsilon-\eta_Q\kappa_Q
             -3\delta_{\dot s}\,s+2\eta_{\mathcal R}\kappa_R\big]_k ,
 \label{eq:BMK-running}
\end{align}
where \(\eta_Q\equiv\eta=\dot Q_s/(H Q_s)\),
\(\kappa=\dot\epsilon/(H\epsilon)\), \(\kappa_Q=\dot\eta_Q/(H\eta_Q)\),
\(\delta_{\dot s}=\dot s/(Hs)\), and
\(\kappa_R=\dot\eta_{\mathcal R}/(H\eta_{\mathcal R})\).

At first order in slow roll, the mode equation derived from
Eq.~\eqref{eq:scalar_action_reduced} takes the same form as the
comoving curvature equation in solid inflation~\cite{Endlich:2012pz}
under the formal replacements
$ c_s\to c_L$, $\eta\to\kappa-2s_L$,
$ \eta_{\mathcal R}\to\epsilon(1+c_L^2)-2s_L$,
where \(c_L\) is the longitudinal phonon speed and
\(s_L=\dot c_L/(Hc_L)\). Equation~\eqref{eq:BMK-ns} then reproduces
the scalar spectral index of solid inflation,
\(n_s-1=2\epsilon c_L^2-\kappa-5s_L\).
Despite this correspondence, the physical origin of superhorizon
evolution differs between the two theories. In solid inflation, it is driven by anisotropic stress, whereas in
\(f(T,\phi,X)\) gravity it arises from the effective curvature mass
induced by the coupling between \(\mathcal R\) and the auxiliary
tetrad variable \(\beta\). This coupling reflects the breaking of local Lorentz symmetry at fixed spin connection.

\subsection{Tensor Perturbations}
\label{sec:tensor_perturbations}

On a spatially flat FLRW background the lapse and shift have no
transverse-traceless tensor component. We therefore take \(N=1\),
\(N^i=0\), and introduce \(h_{ij}\) through the spatial ADM tetrad,
\begin{equation}
 \hat e^a{}_{i}=a\big(\delta^a_i+\tfrac12 h^a{}_{i}\big),
 \qquad \partial^i h_{ij}=0,\qquad h^i{}_i=0 ,
 \label{eq:tensor_adm_triad}
\end{equation}
where \(h_{ij}=h_{ji}\) and spatial indices on perturbations are raised
with \(\delta^{ij}\). In the Weitzenb\"ock gauge we retain the spatial
rotation \(e^a{}_i=(e^{B/2})^a{}_b\hat e^b{}_i\), with
\(B_{ab}=-B_{ba}\), to track its contribution to the quadratic action.
\ref{app:tensor_tetrad_torsion} gives the tetrad, torsion
components, and torsion scalar through second order.

Here \(T^{(1)}=0\) and \(X\) is unperturbed. In the quadratic
action, spatial integrations by parts and transversality eliminate
the mixed \(hB\) term and the crossed gradient of \(h\). The two
\(B^2\) terms cancel. The background pressure equation then eliminates
the term proportional to \(h_{ij}h^{ij}\), giving
\begin{equation}
 S_{hh}^{(2)}=-\frac14\int dt\,d^3x\,a^3f_{,T}
 \left[\dot h_{ij}\dot h^{ij}
 -\frac{\partial_k h_{ij}\partial^k h^{ij}}{a^2}\right].
 \label{eq:tensor_action_reduced}
\end{equation}
For each Fourier mode write
\(h_{ij}=\sum_{\lambda=+,\times}e^\lambda_{ij}h_\lambda\), with
\(e^\lambda_{ij}e^{\lambda'ij*}=2\delta_{\lambda\lambda'}\).
The kinetic coefficient per polarization is \(Q_T=-f_{,T}/2\), and
\(c_T^2=1\). Absence of tensor ghosts requires \(f_{,T}<0\).
In conformal time \(d\tau=dt/a\), define \(v_\lambda=z_T h_\lambda\),
with \(z_T=a\sqrt{2Q_T}\). Up to a boundary term the canonical action
and its Fourier mode equation are
\begin{align}
 S_{hh}^{(2)}&=\frac12\sum_\lambda\int d\tau\,d^3x
 \left[v_\lambda'^2-(\partial v_\lambda)^2
       +\frac{z_T''}{z_T}v_\lambda^2\right],
 \label{eq:tensor_canonical_action}\\
 v_{\lambda k}''&+\left(k^2-\frac{z_T''}{z_T}\right)v_{\lambda k}=0 ,
 \label{eq:tensor_MS}
\end{align}
where primes in this subsection denote \(d/d\tau\). Writing
\(\delta_{f,T}=\dot Q_T/(H Q_T)=\dot f_{,T}/(H f_{,T})\), we obtain
the exact expression
\begin{equation}
 \frac{z_T''}{(aH)^2z_T}=
 \left(1+\frac{\delta_{f,T}}{2}\right)
 \left(2-\epsilon+\frac{\delta_{f,T}}{2}\right)
 +\frac{\dot\delta_{f,T}}{2H}.
 \label{eq:tensor_pump}
\end{equation}
With \(\hat\pi_\lambda=\hat v_\lambda'\), the two polarizations
quantize independently. In the Fourier convention of Eq.~\eqref{eq:BMK-quant},
\[
 \hat v_{\lambda,\mathbf k}=
 v_{\lambda k}\hat a_{\lambda,\mathbf k}
 +v_{\lambda k}^*\hat a^\dagger_{\lambda,-\mathbf k}.
\]
The ladder commutator carries an additional \(\delta_{\lambda\lambda'}\),
and each polarization has the scalar Wronskian normalization.
Treating \(\epsilon\) and \(\delta_{f,T}\) as constant near Hubble
crossing to first order in slow roll gives
\(aH\simeq-(1+\epsilon)/\tau\) and
\(z_T''/z_T\simeq(\nu_T^2-1/4)/\tau^2\), where
\(\nu_T=\tfrac32+\epsilon+\tfrac12\delta_{f,T}\) to this order.
The Bunch--Davies condition selects
\begin{equation}
 v_{\lambda k}(\tau)\simeq\frac{\sqrt{-\pi\tau}}{2}\,
 e^{i\pi(\nu_T+1/2)/2}H_{\nu_T}^{(1)}(-k\tau).
 \label{eq:tensor_Hankel}
\end{equation}

For \(-k\tau\ll1\), the amplitude per polarization is
\begin{equation}
 |h_{\lambda k}|\simeq
 \frac{H_k}{2\sqrt{k^3 Q_{T k}}}
 \left[1+(\mathcal C-1)\epsilon_k
       +\frac{\mathcal C}{2}\delta_{f,T\,k}\right].
 \label{eq:tensor_amplitude_crossing}
\end{equation}
Tensor-sector quantities carrying a subscript \(k\) are evaluated at
\(k=a_kH_k\). The contracted tensor power spectrum is
\begin{equation}
 \begin{aligned}
 \mathcal P_T(k)
 &\equiv 2\sum_{\lambda=+,\times}\frac{k^3}{2\pi^2}
                |h_{\lambda k}|^2\\
 &\simeq\frac{H_k^2}{2\pi^2 Q_{T k}}
 \left[1+2(\mathcal C-1)\epsilon_k+\mathcal C\delta_{f,T\,k}\right].
 \end{aligned}
 \label{eq:tensor_spectrum}
\end{equation}
The factor of two preceding the sum follows from the polarization
contraction. The tensor tilt at first order and its
running at second order are
\begin{align}
 n_T&\equiv\frac{d\ln\mathcal P_T}{d\ln k}
     \simeq[-2\epsilon-\delta_{f,T}]_k,\label{eq:tensor_tilt}\\
 \alpha_T&\equiv\frac{dn_T}{d\ln k}
     \simeq[-2\kappa\epsilon-\kappa_{f_{,T}}\delta_{f,T}]_k,
 \label{eq:tensor-running}
\end{align}
where \(\kappa=\dot\epsilon/(H\epsilon)\) and
\(\kappa_{f_{,T}}=\dot\delta_{f,T}/(H\delta_{f,T})\).

At a common superhorizon time \(t_f\), the tensor-to-scalar ratio is
\(r(k,t_f)=\mathcal P_T(k)/\mathcal P_s(k,t_f)\).
For this ratio, the subscripts \({\rm S}\) and \({\rm T}\) denote scalar
sound-horizon crossing (\(c_s k=aH\)) and tensor Hubble crossing
(\(k=aH\)), respectively.
Using \(\delta_K=-Xf_{,X}/(2H^2 f_{,T})\), the leading amplitudes
at their respective crossings, and the scalar transfer in
Sec.~\ref{sec:MS} gives
\begin{equation}
 r(k,t_f)\simeq16(c_s\delta_K)_{\rm S}
 \frac{(H^2/Q_T)_{\rm T}}{(H^2/Q_T)_{\rm S}}\,e^{2I_k}.
 \label{eq:tensor_scalar_transfer_ratio}
\end{equation}
Here \(I_k=\int_{N_{\rm S}}^{N_f}\eta_{\mathcal R}\,dN\), with \(N=\ln a\).
If scalar superhorizon evolution and background evolution between the two
crossings are negligible at the required accuracy, the leading slow-roll relation
follows from \(\epsilon=\delta_K+\delta_{f,T}\),
\begin{equation}
 r\simeq16c_s\delta_K\simeq8c_s(-n_T-3\delta_{f,T}).
 \label{eq:tensor_consistency}
\end{equation}
For \(c_s=1\), we recover our \(f(T,\phi)\) result \cite{GonzalezEspinoza:2020azh}. The correction
\(-24c_s\delta_{f,T}\) has the sign of \(\dot f_{,T}\) since \(f_{,T}<0\).
It suppresses \(r\) for \(\delta_{f,T}>0\) and enhances it for \(\delta_{f,T}<0\).
Nonlinear \(X\) terms enter through \(c_s\), \(X\)--\(T\) mixing through
\(c_s\) and \(\delta_{f,T}\), and \(X\)--\(\phi\) couplings through the background.

\section{Concluding Remarks}
\label{sec:conclusions}

We have extended our analysis of \(f(T,\phi)\) inflation~\cite{GonzalezEspinoza:2020azh}
to \(f(T,\phi,X)\) models, a sector of teleparallel Horndeski
gravity~\cite{Bahamonde:2019shr} with general dependence on the inflaton
kinetic term \(X\). We obtain the scalar and tensor power spectra and
their spectral indices to first order in slow roll, and the runnings
of both indices to second order.

On inflationary backgrounds with \(f_{,TT}\ne0\), the curvature perturbation is the only propagating
scalar at quadratic order on the rolling backgrounds considered here.
Kinetic interactions can modify the scalar tilt through both
\(s\) and \(\eta_{\mathcal R}\). The dominant curvature mode can
evolve slowly outside the sound horizon, as in solid inflation.
In the solid, anisotropic stress drives this evolution, whereas here
it arises from the effective mass generated by the tetrad constraints.
The cumulative correction to the scalar power is negligible when
\(2\bigl|\int_{N_k}^{N_f}\eta_{\mathcal R}\,dN\bigr|\ll1\).
Within this regime, a nearly constant \(\eta_{\mathcal R}\) gives
a correction proportional to the number of e-folds since exit.

Both tensor polarizations propagate at the speed of light. When
superhorizon scalar evolution and background changes between the two
horizon exits are negligible, the leading consistency relation for \(r\)
recovers our earlier result for \(c_s=1\). At fixed \(c_s\) and \(n_T\),
\(r\) lies below \(-8c_s n_T\) for decreasing \(f_{,T}\)
(\(\delta_{f,T}>0\)) and above it for increasing \(f_{,T}\)
(\(\delta_{f,T}<0\)). Nonlinear terms in \(X\) and \(X\)-\(T\) couplings can enhance or
suppress \(r\), potentially distinguishing these models from their
\(f(T,\phi)\) counterparts through observations.

Numerical integration of the full Mukhanov-Sasaki equations yields
both primordial spectra beyond slow roll. A transient phase of ultra-slow roll can enhance scalar power on
scales relevant to primordial black hole formation~\cite{Ballesteros:2017fsr,Sasaki:2025frv,Shankaranarayanan:2026hnn}.
We found such an enhancement in power-law and exponential \(f(T)\)
models coupled to an inflaton~\cite{Villalobos-Silva:2026deu}.
Since a nonzero curvature mass permits superhorizon evolution even
during slow roll~\cite{Ballesteros:2018wlw}, the peak amplitude
can continue to change after the ultra-slow-roll phase ends. Our framework allows us to investigate whether nonlinear kinetic
terms and their couplings to torsion further amplify or suppress
this peak.

\begin{acknowledgments}
E. Ubilluz acknowledges financial support through scholarships from the Master's
Program in Physics at the University of Tarapac\'a. G. Otalora acknowledges
financial support from the Direcci\'on de Investigaci\'on, Postgrado y
Transferencia Tecnol\'ogica de la Universidad de Tarapac\'a through
Proyecto UTA Mayor 4748-26.
\end{acknowledgments}

\appendix

\section{Scalar perturbations of the tetrad and torsion}
\label{app:scalar_tetrad_torsion}

We retain terms through second order in $\alpha$, $\psi$,
$\mathcal R$, and $\beta$. We use
$\partial^i=\delta^{ij}\partial_j$,
$\partial^a=\delta^a_i\partial^i$, and
$(\partial F)^2=\partial_i F\,\partial^i F$.

\paragraph{Tetrad and inverse tetrad.}
The ADM coframe in Eq.~\eqref{eq:scalar_adm_coframe} gives
\begin{equation}
\begin{aligned}
 \hat e^0{}_{0}&=1+\alpha, \qquad \hat e^0{}_{i}=0,\\
 \hat e^a{}_{0}&=a^{-1}(1-\mathcal R)\partial^a\psi,\\
 \hat e^a{}_{i}&=a(1+\mathcal R+\tfrac12\mathcal R^2)\delta^a_i .
\end{aligned}
\label{eq:scalar_adm_tetrad_components}
\end{equation}
Its inverse has components
\begin{equation}
\begin{aligned}
 \hat e_0{}^{0}&=1-\alpha+\alpha^2, \qquad \hat e_a{}^0=0,\\
 \hat e_0{}^{i}&=-a^{-2}(1-\alpha-2\mathcal R)\partial^i\psi,\\
 \hat e_a{}^{i}&=a^{-1}(1-\mathcal R+\tfrac12\mathcal R^2)\delta_a^i .
\end{aligned}
\label{eq:scalar_adm_inverse_components}
\end{equation}
For the longitudinal boost,
$\mathcal X^0{}_a=\delta_{ab}\mathcal X^b{}_0
=ae^{\mathcal R}\partial_a\beta$.
Expanding Eq.~\eqref{eq:scalar_lorentz_tetrad} gives
\begin{equation}
\begin{aligned}
 e^0{}_{0}&=1+\alpha+\partial_i\beta\,\partial^i\psi
                     +\tfrac12a^2(\partial\beta)^2,\\
 e^0{}_{i}&=a^2(1+2\mathcal R)\partial_i\beta,\\
 e^a{}_{0}&=a^{-1}(1-\mathcal R)\partial^a\psi
                  +a(1+\mathcal R+\alpha)\partial^a\beta,\\
 e^a{}_{i}&=a(1+\mathcal R+\tfrac12\mathcal R^2)\delta^a_i
                    +\tfrac12a^3\partial^a\beta\,\partial_i\beta .
\end{aligned}
\label{eq:scalar_boosted_tetrad_components}
\end{equation}
The inverse $e_A{}^\mu=\hat e_B{}^\mu(\Lambda^{-1})^B{}_A$ is
\begin{equation}
\begin{aligned}
 e_0{}^0 &=1-\alpha+\alpha^2+\tfrac12a^2(\partial\beta)^2,\\
 e_0{}^i &=-\partial^i\beta-a^{-2}(1-\alpha-2\mathcal R)\partial^i\psi,\\
 e_a{}^0 &=-a(1+\mathcal R-\alpha)\partial_a\beta,\\
 e_a{}^i &=a^{-1}(1-\mathcal R+\tfrac12\mathcal R^2)\delta_a^i\\
 &\quad+a^{-1}\partial_a\beta\,\partial^i\psi
                    +\tfrac12a\partial_a\beta\,\partial^i\beta .
\end{aligned}
\label{eq:scalar_boosted_inverse_components}
\end{equation}

\paragraph{Torsion tensor.}
In the Weitzenb\"ock gauge the torsion tensor is
$T^\rho{}_{\mu\nu}=e_A{}^\rho(\partial_\mu e^A{}_{\nu}
-\partial_\nu e^A{}_{\mu})$. Its independent components are
\begin{equation}
\begin{aligned}
 T^0{}_{0i}={}&a^2(1+2\mathcal R-\alpha)
                     (H\partial_i\beta+\partial_i\dot\beta)\\
 &+a^2\dot{\mathcal R}\,\partial_i\beta
                 -(1-\alpha)\partial_i\alpha
                 -\partial^j\psi\,\partial_j\partial_i\beta,\\
 T^0{}_{ij}={}&a^2(\partial_i\mathcal R\,\partial_j\beta
                        -\partial_j\mathcal R\,\partial_i\beta),\\
 T^i{}_{jk}={}&\delta^i_k\partial_j\mathcal R-\delta^i_j\partial_k\mathcal R\\
 &+\tfrac12a^2\bigl(\partial_k\beta\,\partial^i\partial_j\beta
                    -\partial_j\beta\,\partial^i\partial_k\beta\bigr),\\
 T^i{}_{0j}={}&(H+\dot{\mathcal R})\delta^i_j
                      -a^{-2}(1-2\mathcal R)\partial^i\partial_j\psi\\
 &-(1+\alpha)\partial^i\partial_j\beta
                      -\partial^i\beta\,\partial_j\mathcal R\\
 &+a^{-2}\partial^i\psi\,(\partial_j\mathcal R+\partial_j\alpha)
                    -\partial^i\psi\,(H\partial_j\beta+\partial_j\dot\beta)\\
 &+\tfrac12a^2\bigl(\partial^i\dot\beta\,\partial_j\beta
                      -\partial^i\beta\,\partial_j\dot\beta\bigr).
\end{aligned}
\label{eq:scalar_torsion_tensor_components}
\end{equation}
Contracting the first two indices gives
\begin{equation}
\begin{aligned}
 T^\mu{}_{\mu0}={}&-3(H+\dot{\mathcal R})
                    +a^{-2}(1-2\mathcal R)\partial^2\psi\\
 &+(1+\alpha)\partial^2\beta+\partial^i\beta\,\partial_i\mathcal R\\
 &-a^{-2}\partial^i\psi\,(\partial_i\mathcal R+\partial_i\alpha)
                   +\partial^i\psi\,(H\partial_i\beta+\partial_i\dot\beta),\\
 T^\mu{}_{\mu k}={}&a^2(1+2\mathcal R-\alpha)
                   (H\partial_k\beta+\partial_k\dot\beta)\\
 &+a^2\dot{\mathcal R}\,\partial_k\beta-(1-\alpha)\partial_k\alpha\\
 &-2\partial_k\mathcal R-\partial^j\psi\,\partial_j\partial_k\beta\\
 &+\tfrac12a^2\bigl(\partial^2\beta\,\partial_k\beta
                   -\partial^i\beta\,\partial_i\partial_k\beta\bigr).
\end{aligned}
\label{eq:scalar_torsion_tensor_traces}
\end{equation}

\paragraph{Torsion scalar.}
Writing $T=T^{(0)}+T^{(1)}+T^{(2)}+\mathcal O(3)$, the contraction
$T=S_\rho{}^{\mu\nu}T^\rho{}_{\mu\nu}$ yields
\begin{equation}
\begin{aligned}
 T^{(0)}&=\bar T=6H^2,\\
 T^{(1)}&=12H(\dot{\mathcal R}-H\alpha)
              -4H(a^{-2}\partial^2\psi+\partial^2\beta).
\end{aligned}
\label{eq:scalar_torsion_linear_term}
\end{equation}
The quadratic contribution is
\begin{equation}
\begin{aligned}
 T^{(2)}={}&6\dot{\mathcal R}^{\,2}-24H\alpha\dot{\mathcal R}
                   +18H^2\alpha^2\\
 &-4\dot{\mathcal R}(a^{-2}\partial^2\psi+\partial^2\beta)
                    +(a^{-2}\partial^2\psi+\partial^2\beta)^2\\
 &-a^{-4}(\partial_i\partial_j\psi)(\partial^i\partial^j\psi)
                    -(\partial_i\partial_j\beta)(\partial^i\partial^j\beta)\\
 &-2a^{-2}(\partial_i\partial_j\psi)(\partial^i\partial^j\beta)\\
 &+8Ha^{-2}(\alpha+\mathcal R)\partial^2\psi
                   +4H\alpha\,\partial^2\beta\\
 &-4Ha^{-2}\partial_i\mathcal R\,\partial^i\psi
                   -4a^{-2}\partial_i\alpha\,\partial^i\mathcal R\\
 &-2a^{-2}(\partial\mathcal R)^2+4\partial^i\mathcal R\,\partial_i\dot\beta .
\end{aligned}
\label{eq:scalar_torsion_quadratic_term}
\end{equation}

\section{Tensor perturbations of the tetrad and torsion}
\label{app:tensor_tetrad_torsion}

We use \(T^\rho{}_{\mu\nu}
=e_A{}^\rho(\partial_\mu e^A{}_\nu-\partial_\nu e^A{}_\mu)\)
and \(T_\mu=T^\nu{}_{\nu\mu}\) in the Weitzenb\"ock gauge.
All expressions below are truncated at second order, with
\(T=T^{(0)}+T^{(1)}+T^{(2)}\). Spatial indices on \(h\) and \(B\)
are identified with the background triad and contracted with
\(\delta_{ij}\).

\paragraph{Tetrad and induced metric.}
With \(\gamma=h+B\), the spatial tetrad and its inverse obtained from
Eq.~\eqref{eq:tensor_adm_triad} are
\begin{equation}
 \begin{aligned}
 e^a{}_i&=a\big[\mathbf 1+\tfrac12\gamma
                     +\tfrac14 Bh+\tfrac18 B^2\big]^a{}_i,\\
 e_a{}^i&=a^{-1}\big[\mathbf 1-\tfrac12\gamma+\tfrac14 h^2
                     +\tfrac14 hB+\tfrac18 B^2\big]^i{}_a .
 \end{aligned}
 \label{eq:tensor_tetrads}
\end{equation}
Here juxtaposition denotes matrix multiplication, e.g.,
\((Bh)^a{}_i=B^a{}_j h^j{}_i\). The temporal components are
\(e^0{}_0=1\) and \(e^0{}_i=e^a{}_0=0\). The spatial rotation
cancels from the metric and determinant,
\begin{equation}
 \begin{aligned}
 g_{ij}&=a^2\big[\mathbf 1+h+\tfrac14 h^2\big]_{ij},\\
 g^{ij}&=a^{-2}\big[\mathbf 1-h+\tfrac34 h^2\big]^{ij},\\
 e&=a^3\big(1-\tfrac18 h_{ij}h^{ij}\big).
 \end{aligned}
 \label{eq:tensor_metric_det}
\end{equation}

\paragraph{Torsion tensor and trace.}
Writing \([A,C]=AC-CA\), the independent nonzero components are
\begin{equation}
 \begin{aligned}
 T^i{}_{0j}={}&H\delta^i_j+\tfrac12\dot\gamma^i{}_j
 -\tfrac14(h\dot h)^i{}_j\\
 &+\tfrac14[\dot B,h]^i{}_j+\tfrac18[\dot B,B]^i{}_j,\\
 T^i{}_{jk}={}&\big\{\tfrac12\partial_j\gamma^i{}_k
 -\tfrac14 h^i{}_m\partial_j h^m{}_k\\
 &+\tfrac14[\partial_j B,h]^i{}_k+\tfrac18[\partial_j B,B]^i{}_k
 \big\}-(j\leftrightarrow k).
 \end{aligned}
 \label{eq:tensor_torsion_components}
\end{equation}
Here \(T^0{}_{\mu\nu}=0\), and antisymmetry fixes \(T^i{}_{j0}\).
Taking the trace and using \(\partial_i h^i{}_k=0\) yields
\begin{equation}
 \begin{aligned}
 T_0={}&-3H+\tfrac14 h_{ij}\dot h^{ij},\\
 T_k={}&\tfrac12\partial_i B^i{}_k
 -\tfrac14 h^i{}_m(\partial_i h^m{}_k-\partial_k h^m{}_i)\\
 &+\tfrac14[\partial_i B,h]^i{}_k+\tfrac18[\partial_i B,B]^i{}_k .
 \end{aligned}
 \label{eq:tensor_torsion_trace}
\end{equation}

\paragraph{Torsion scalar and quadratic action.}
The background and linear terms are \(T^{(0)}=6H^2\) and \(T^{(1)}=0\).
Writing \(D_j=\partial_i B^i{}_j\), the local quadratic term is
\begin{equation}
 \begin{aligned}
 T^{(2)}={}&-Hh_{ij}\dot h^{ij}-\tfrac14\dot h_{ij}\dot h^{ij}\\
 &+\frac{1}{4a^2}\big[
    \partial_i h_{jk}\partial^i h^{jk}
   -\partial_i h_{jk}\partial^k h^{ij}\\
 &\hspace{11mm}+2\partial_i h_{kj}\partial^k B^{ij}
   +\partial_k B_{ij}\partial^i B^{kj}-D_jD^j\big].
 \end{aligned}
 \label{eq:tensor_torsion_scalar}
\end{equation}
The terms \(\partial_i h_{jk}\partial^k h^{ij}\) and
\(\partial_i h_{kj}\partial^k B^{ij}\) integrate to zero by
transversality. With the same spatial boundary conditions,
\(\int d^3x\,\partial_k B_{ij}\partial^i B^{kj}
=\int d^3x\,D_jD^j\). Since \(f_{,T}\) is homogeneous on the
background, these identities apply inside the quadratic action.

Using \(X^{(1)}=X^{(2)}=0\) and Eq.~\eqref{eq:tensor_metric_det},
the quadratic Lagrangian density is
\(\mathcal L^{(2)}=a^3[f_{,T}T^{(2)}-f h_{ij}h^{ij}/8]\).
After integration by parts in time, the terms proportional to
\(h_{ij}h^{ij}\) cancel by the spatial background equation, Eq.~\eqref{Eq:Friedmann_second}.
The remaining kinetic and gradient terms give Eq.~\eqref{eq:tensor_action_reduced}.

\bibliographystyle{elsarticle-num}
\bibliography{References-2}

\end{document}